\documentclass[10pt,journal,compsoc,letterpaper]{IEEEtran}

\usepackage{amsmath,amssymb,bm}
\usepackage{graphicx}
\usepackage{booktabs}
\usepackage{multirow}
\usepackage{tabularx}
\usepackage{array}
\usepackage{siunitx}
\usepackage{algorithm}\usepackage{algpseudocode}
\usepackage{xcolor}
\usepackage{url}
\usepackage{microtype}
\usepackage{placeins}
\usepackage{cite}
\usepackage[hidelinks]{hyperref}

\graphicspath{{figures/}}
\newcommand{\StaticLB}{\texttt{Static-LB}}
\newcommand{\RFR}{\textsc{RFR}}
\newcommand{\Pool}{\texttt{Pool}}
\newcommand{\Sync}{\texttt{Sync}}
\newcommand{\Async}{\texttt{Async}}
\newcommand{\None}{\texttt{None-LB}}

\begin{document}
\title{Runtime Frontier Node Redistribution for Parallel Branch-and-Bound in MILP-Based Behavioral Synthesis}

\author{Mahmood~Fazlali and Mahdi~Movahedian~Moghaddam%
\thanks{M. Fazlali (corresponding author) is with the Department of Computer Science, School of Physics, Engineering and Computer Science, University of Hertfordshire, United Kingdom. E-mail: m.fazlali@herts.ac.uk. ORCID: 0000-0002-1701-5562.}%
\thanks{M. Movahedian Moghaddam is with the Department of Computer and Data Science, Faculty of Mathematical Sciences, Shahid Beheshti University, Tehran, Iran. E-mail: m\_movahedian@sbu.ac.ir. ORCID: 0000-0002-6513-5251.}
}
\hypersetup{pdftitle={Runtime Frontier Node Redistribution for Parallel Branch-and-Bound in MILP-Based Behavioral Synthesis},pdfauthor={Mahmood Fazlali and Mahdi Movahedian Moghaddam}}
\maketitle

\begin{abstract}
Exact mixed-integer linear programming (MILP) formulations can provide globally optimal scheduling and resource-binding solutions in high-level synthesis (HLS), but their branch-and-bound (B\&B) search is irregular. Subtree cost is not known in advance, incumbent timing changes pruning, and a fixed distributed partition can develop a long completion tail. We introduce Runtime Frontier Redistribution (RFR), a coordinator-mediated protocol for distributed B\&B. RFR preserves exact search semantics while reassigning live, unexplored frontier nodes when compute workers become idle. Each worker maintains a persistent best-bound search session and can donate unexplored frontier work together with its inherited lower bound. The coordinator manages global incumbent propagation, work redistribution, and exact termination without performing LP solves. We evaluate RFR on ten HLS MILP configurations derived from six MediaBench data-flow graphs across six MPI process counts. RFR certifies optimality in 59 of 60 configurations, compared with 48 of 60 for a fixed-ownership MPI baseline, and achieves an 8.08$\times$ geometric-mean same-process-count runtime advantage on configurations solved by both methods. Additional analysis links these gains to reduced long-tail imbalance and changes in search effort, while a six-method ablation shows that incumbent sharing and pre-generated task pooling do not reproduce the benefit of live frontier redistribution.
\end{abstract}

\section{Introduction}\label{sec:intro}

High-level synthesis (HLS) translates behavioral or software-level descriptions into register-transfer-level implementations while optimizing performance and resource constraints \cite{gajski1992hls,coussy2009intro,cong2011fpga}. As HLS applications and target architectures become increasingly complex, the scalability of the underlying optimization procedures remains an important concern. Scheduling is a particularly demanding stage because operation dependencies, execution times, and resource conflicts must be resolved simultaneously. Although heuristic approaches offer practical solutions, exact optimization formulations remain valuable when global optimality or reference-quality schedules are required \cite{paulin1989force,dai2018exact}. In mixed-integer linear programming (MILP)-based scheduling, however, obtaining and certifying an optimal solution can require an extensive branch-and-bound (B\&B) search.

Parallel B\&B offers an opportunity to reduce this computational cost, but its irregular search structure makes efficient work distribution difficult. The size and computational cost of a subtree are generally unknown before exploration, while branching decisions, LP relaxations, and incumbent updates continually change the amount of remaining work. Consequently, an initially balanced partition may become highly imbalanced during execution. Under fixed subtree ownership, some workers may exhaust their assigned regions while others continue exploring expensive subtrees, producing a long completion tail and limiting the benefits of additional processors. This challenge is well recognized in parallel tree-search research \cite{gendron1994survey,morrison2016survey,ralphs2018parallel}.

The same difficulty arises in exact HLS optimization. Previous work developed shared-memory parallelizations of a custom B\&B solver for MILP-based behavioral synthesis \cite{fallah2021parallel} and subsequently introduced frequency-guided subtree decomposition to improve initial workload distribution \cite{fazlali2025static}. Although such structural partitioning provides a useful starting point, it cannot predict how the computational demands of different search regions will evolve. In the distributed MPI implementation considered here, fixed ownership prevents idle workers from assisting workers whose assigned subtrees become unexpectedly expensive. The central question is therefore how to adapt work ownership during search without changing the underlying optimization model or compromising the exactness of B\&B.

To address this problem, we propose Runtime Frontier Redistribution (\RFR{}), a coordinator-mediated approach that dynamically transfers unexplored B\&B frontier nodes among MPI workers. Unlike a fixed partitioning scheme, \RFR{} allows work ownership to change in response to runtime imbalance while preserving persistent local search states and valid bound information. The approach retains the same HLS MILP formulation, LP backend, and local B\&B rules as the fixed-ownership MPI baseline, denoted \StaticLB{}. This controlled design enables the effects of live work redistribution to be examined separately from changes to the optimization formulation or solver infrastructure.

The main contributions of this work are as follows:
\begin{itemize}
    \item We develop an exact, coordinator-mediated runtime frontier-redistribution protocol for distributed B\&B in MILP-based behavioral synthesis. The protocol enables dynamic transfer of unexplored search regions while preserving valid subproblem bounds, incumbent propagation, and correct global termination.

    \item We establish a controlled comparison that distinguishes live frontier redistribution from alternative parallel-search mechanisms, including fixed frequency-guided decomposition, synchronous and asynchronous incumbent sharing, and dynamic assignment from a pre-generated task pool.

    \item We analyze both performance and search behavior, including runtime, solution certification, workload imbalance, communication overhead, and search effort, to distinguish improved workload distribution from redistribution-induced search-order effects.
\end{itemize}

Experiments on MediaBench-derived HLS MILP configurations demonstrate that \RFR{} improves the robustness and efficiency of distributed exact search relative to \StaticLB{}. Across the evaluated benchmark and process-count combinations, \RFR{} certifies optimality in 59 of 60 configurations, compared with 48 of 60 for \StaticLB{}. On configurations solved by both methods, it achieves an $8.08\times$ geometric-mean runtime advantage. The results also indicate that runtime redistribution influences search behavior as well as workload distribution, with performance depending on the evolving search trajectory.

The remainder of the paper is organized as follows. Section~\ref{sec:related} reviews related work on exact HLS optimization and parallel B\&B. Section~\ref{sec:model} summarizes the common MILP model and describes the B\&B engine. Section~\ref{sec:method} presents the proposed \RFR{} approach. Section~\ref{sec:exp} introduces the experimental methodology, followed by the results in Section~\ref{sec:results} and the ablation study in Section~\ref{sec:ablation}. Section~\ref{sec:discussion} discusses the observed mechanisms and limitations, and Section~\ref{sec:conclusion} concludes the paper.

\section{Background and related work}\label{sec:related}
In this section, We first summarize exact scheduling in high-level synthesis, then discuss parallel tree search and dynamic load balancing, followed by representative parallel B\&B architectures. We conclude by positioning the proposed runtime frontier redistribution relative to prior exact-search approaches for behavioral synthesis.
\subsection{High-level synthesis and the scheduling problem}
HLS translates behavioral descriptions into hardware through scheduling, allocation, and binding \cite{gajski1992hls,coussy2009intro}. The field has evolved from early behavioral-synthesis systems toward C/C++-based FPGA design flows and increasingly deployment-oriented toolchains \cite{meeus2012overview,nane2016survey,cong2011fpga}. Recent retrospectives still identify compilation quality, timing closure, memory behavior, and design-space exploration as important challenges, while LegUp and Bambu provide representative open research infrastructures for end-to-end HLS studies \cite{cong2022today,canis2011legup,ferrandi2021bambu}.

Scheduling methods differ mainly in how timing and resource constraints are represented. Force-directed scheduling is heuristic \cite{paulin1989force}, whereas SDC-based methods efficiently encode broad classes of timing relations and have been extended to modulo and recurrence-aware scheduling \cite{cong2006sdc,zhang2013modulo,rosa2021noniterative}. Exact approaches use ILP, joint SDC/SAT, or SAT-based formulations to capture resource conflicts and disjunctive decisions \cite{oppermann2016ilp,dai2018exact,fiege2023bloop,fiege2025sat}; related work has also considered verified scheduling, implementation feedback, and learning-assisted dependency modeling \cite{herklotz2024hyperblock,ye2024isdc,qin2025odg}. Dynamic and hybrid HLS approaches improve execution flexibility \cite{josipovic2018dynamic,josipovic2020dynamatic,cheng2022dass}, but they concern operation scheduling in the synthesized hardware. Our focus is instead the parallel execution of an existing exact MILP-based B\&B solver, with the optimization model held fixed.

\subsection{Parallel tree search and dynamic load balancing}
Parallel B\&B is difficult because subtree cost and useful remaining work are revealed only during search, while incumbent updates can change pruning. Surveys therefore treat search strategy, branching, bounding, communication, and work distribution as coupled design choices \cite{gendron1994survey,morrison2016survey,ralphs2018parallel}. Unlike embarrassingly parallel workloads, new B\&B tasks emerge recursively and their usefulness can change after a better incumbent is found. Early message-passing and parallel depth-first methods already used runtime work redistribution \cite{karp1988randomized,rao1987dfs1,kumar1987dfs2}, and broader load-balancing studies showed the value of dynamic schemes when task sizes are heterogeneous and hard to predict \cite{willebeek1993loadbal,kumar1994loadbal}. These observations are directly relevant to B\&B subtrees, whose realized costs may differ sharply despite similar initial structure.

Work stealing provides a general abstraction for irregular parallelism \cite{blumofe1999workstealing,dinan2009stealing}, but B\&B has an additional search-order effect: changing the order of explored nodes can alter incumbent discovery and therefore the total search effort. This behavior has been demonstrated in parallel tree search and replicability studies \cite{mccreesh2015shape,archibald2018replicable}. Accordingly, our evaluation reports processed-node and LP-work metrics in addition to utilization-related measures.

\subsection{Parallel B\&B software architectures}
Existing frameworks span static and dynamic ownership models. SYMPHONY supports multiple parallel execution modes, while ALPS separates application-specific search logic from reusable parallel-search services \cite{ralphs2005symphony,xu2005alps,ralphs2004library}. Experience with ALPS-based parallel integer programming also shows that communication, synchronization, and knowledge transfer can limit scalability \cite{xu2009parallelip}. PEBBL uses distributed subproblem pools with load balancing and termination support, whereas SelfSplit deliberately assigns predetermined disjoint search regions to reduce communication \cite{eckstein2015pebbl,fischetti2018selfsplit}. ParaSCIP provides dynamic distributed MIP coordination, while FiberSCIP focuses on shared-memory parallelization and deterministic execution \cite{shinano2016parascip,shinano2018fiberscip}. Together, these systems illustrate the tradeoff between low coordination overhead and the ability to react when realized subtree costs differ from their initial estimates.

Recent work extends dynamic search across heterogeneous and large-scale environments, including CPU/GPU B\&B, distributed graph-edit-distance search, Chapel-based tree search, semi-centralized branching, PGAS/GPU work stealing, and exact qubit allocation \cite{vu2016heterogeneous,dabah2022ged,helbecque2023p3dfs,pastrana2023semicentralized,helbecque2025pgas,valois2026qubit}. Table~\ref{tab:positioning} summarizes representative architectures. Our narrower objective is to add live frontier redistribution to the existing HLS solver without replacing its MILP model or local B\&B engine.

\subsection{Parallel exact search for behavioral synthesis and the remaining gap}
Parallel exact search has previously been applied directly to HLS scheduling. Chen et al. proposed a two-phase B\&B framework that uses partial-search heuristics to obtain tighter initial schedules and then combines bound sharing with speculative collaborative search \cite{chen2017twophase}. Its emphasis is search-space reduction and cooperation among parallel tasks rather than runtime transfer of live frontier ownership. Our closest predecessors use the same behavioral-synthesis formulation considered here: shared-memory node- and sub-node-level B\&B parallelization \cite{fallah2021parallel}, followed by frequency-guided subtree decomposition based on binary-variable occurrence in generated constraints \cite{fazlali2025static}. The \StaticLB{} baseline in this paper transfers that splitting rule to MPI processes with fixed ownership of disjoint regions. The published work supplies the partitioning heuristic; the distributed fixed-ownership implementation and all MPI measurements reported here are newly evaluated in the present campaign.

The remaining limitation is that structural information available before search is only a proxy for realized subtree cost. Prefixes with similar depth or model structure can diverge after LP relaxation, branching, incumbent updates, and pruning. Static ownership can therefore develop a long completion tail, whereas live redistribution can reduce that risk at the cost of communication and possible search-order perturbation \cite{gendron1994survey,kumar1994loadbal,mccreesh2015shape}. Generic frameworks show that live transfer is feasible. However, replacing the HLS solver with ALPS~\cite{xu2009parallelip}, PEBBL~\cite{eckstein2015pebbl}, ParaSCIP~\cite{shinano2016parascip}, or another full framework would also alter solver infrastructure, including branching, node selection, presolve, and knowledge sharing. Such changes would confound the effect of redistribution that this study aims to isolate.

\RFR{} is therefore a controlled extension of the fixed-ownership MPI \StaticLB{} baseline. The MILP, LP backend, local best-bound search, and frequency information remain unchanged; only ownership of unexplored live frontier nodes becomes transferable. The ablation separately evaluates incumbent sharing, a pre-generated task pool, and live frontier transfer so that the specific contribution of runtime ownership redistribution can be isolated.

Table~\ref{tab:positioning} positions this distinction relative to representative parallel tree-search mechanisms.

\begin{table*}[t]
\centering
\caption{Positioning of representative parallel tree-search mechanisms relative to the proposed HLS-specific runtime frontier redistribution.}
\label{tab:positioning}
\begin{tabularx}{\textwidth}{@{}p{0.18\textwidth}p{0.17\textwidth}p{0.19\textwidth}p{0.17\textwidth}X@{}}
\toprule
Approach & Domain / platform & Work organization & Live runtime transfer & Relation to this work \\
\midrule
SelfSplit \cite{fischetti2018selfsplit}
& Generic MILP
& Static disjoint tree portions
& No
& Low communication; no reaction to runtime imbalance. \\

ALPS \cite{xu2005alps,xu2009parallelip}
& Generic tree search / MPI
& Distributed search knowledge and subproblems
& Yes
& General parallel tree-search framework. \\

PEBBL \cite{eckstein2015pebbl}
& Generic B\&B / MPI
& Distributed subproblem pools
& Yes
& Scalable B\&B with load balancing and termination. \\

ParaSCIP \cite{shinano2016parascip}
& Generic MIP / HPC
& Distributed solver coordination
& Yes
& Distributed MIP with dynamic balancing. \\

P3D-DFS \cite{helbecque2023p3dfs}
& Generic tree search / Chapel
& Distributed DFS data structure
& Yes
& Distributed DFS with dynamic load balancing. \\

Semi-centralized branching \cite{pastrana2023semicentralized}
& Generic branching algorithms
& Dynamic priority tree
& Yes
& Lightweight semi-centralized coordination. \\

PGAS B\&B \cite{helbecque2025pgas}
& Combinatorial B\&B / GPU clusters
& Pool + locality-aware stealing
& Yes
& Large-scale B\&B with inter-node work stealing. \\

Frequency-guided decomposition \cite{fazlali2025static}
& HLS MILP / shared memory
& Frequency-ranked subtree splitting
& No
& Shared-memory frequency-guided splitting. \\

\StaticLB{} (evaluated here)
& HLS MILP / MPI
& Frequency-ranked fixed prefixes
& No
& Fixed-ownership MPI baseline. \\

This work (\RFR{})
& HLS MILP / MPI
& Coarse static prefixes + persistent local frontiers
& Yes, unexplored frontier nodes
& Live frontier transfer on the same HLS search stack. \\
\bottomrule
\end{tabularx}
\end{table*}

A final interpretive issue is that faster parallel B\&B does not necessarily imply only better load balance. Redistribution can alter incumbent timing, pruning, and total search work \cite{mccreesh2015shape,archibald2018replicable}. Sections~\ref{sec:results}--\ref{sec:discussion} therefore report node counts and cumulative LP work alongside imbalance, idle time, and communication overhead.

\section{HLS MILP and branch-and-bound engine}\label{sec:model}
\subsection{Resource-constrained behavioral-synthesis model}
All methods evaluated in this study use the same resource-constrained behavioral-synthesis MILP formulation. The model jointly represents operation scheduling, resource binding and ordering, precedence constraints, and makespan minimization. The formulation itself is not a contribution of this work. To keep the main paper focused on the proposed parallel search mechanism, the complete formulation and a small illustrative scheduling and binding example are provided in Appendix~\ref{app:milp}.

\subsection{Custom B\&B and LP-relaxation backend}
The custom B\&B solver, rather than CPLEX's internal MIP engine, manages branching, frontier management, incumbent handling, and pruning. CPLEX 12.6.0 solves only continuous LP relaxations \cite{cplex126}. Binary variables are relaxed to $[0,1]$ unless fixed by the current B\&B path. CPLEX uses the Sifting root algorithm and is restricted to one thread per MPI process so that observed parallelism comes from the distributed B\&B layer.

All reported methods use best-bound node selection. At a fractional LP solution, the branching variable is the unfixed binary variable closest to $0.5$; model-constraint occurrence breaks near ties. The child matching the LP value is generated first. A frontier item also carries an inherited lower bound. If that bound already exceeds the incumbent, the item is pruned before a new LP solve; otherwise the node is counted as processed and its LP relaxation is solved. Structural pruning and the list-schedule incumbent bound are disabled in the main campaign so that the search semantics are common across methods.
\section{The Proposed Runtime Frontier Redistribution}\label{sec:method}
The MPI \StaticLB{} baseline evaluated in this study uses the constraint-frequency ranking introduced for shared-memory decomposition in \cite{fazlali2025static}. It first ranks each binary variable $x_j$ by its constraint occurrence
\begin{equation}
\begin{aligned}\phi_j=\#\{&\text{generated equality/inequality rows}\\&\text{with a nonzero coefficient for }x_j\},\end{aligned}
\end{equation}
and branches on high-frequency variables to form disjoint binary prefixes. This improves the initial decomposition but does not change ownership after execution begins. Once a prefix is assigned, its worker remains responsible for the resulting sub-tree until that local search is exhausted. Consequently, if one assigned region develops into a substantially heavier search, workers that finish earlier cannot assist it; the fixed ownership can therefore produce a long completion tail. 

\begin{figure}[!t]
\centering
\includegraphics[width=0.92\columnwidth]{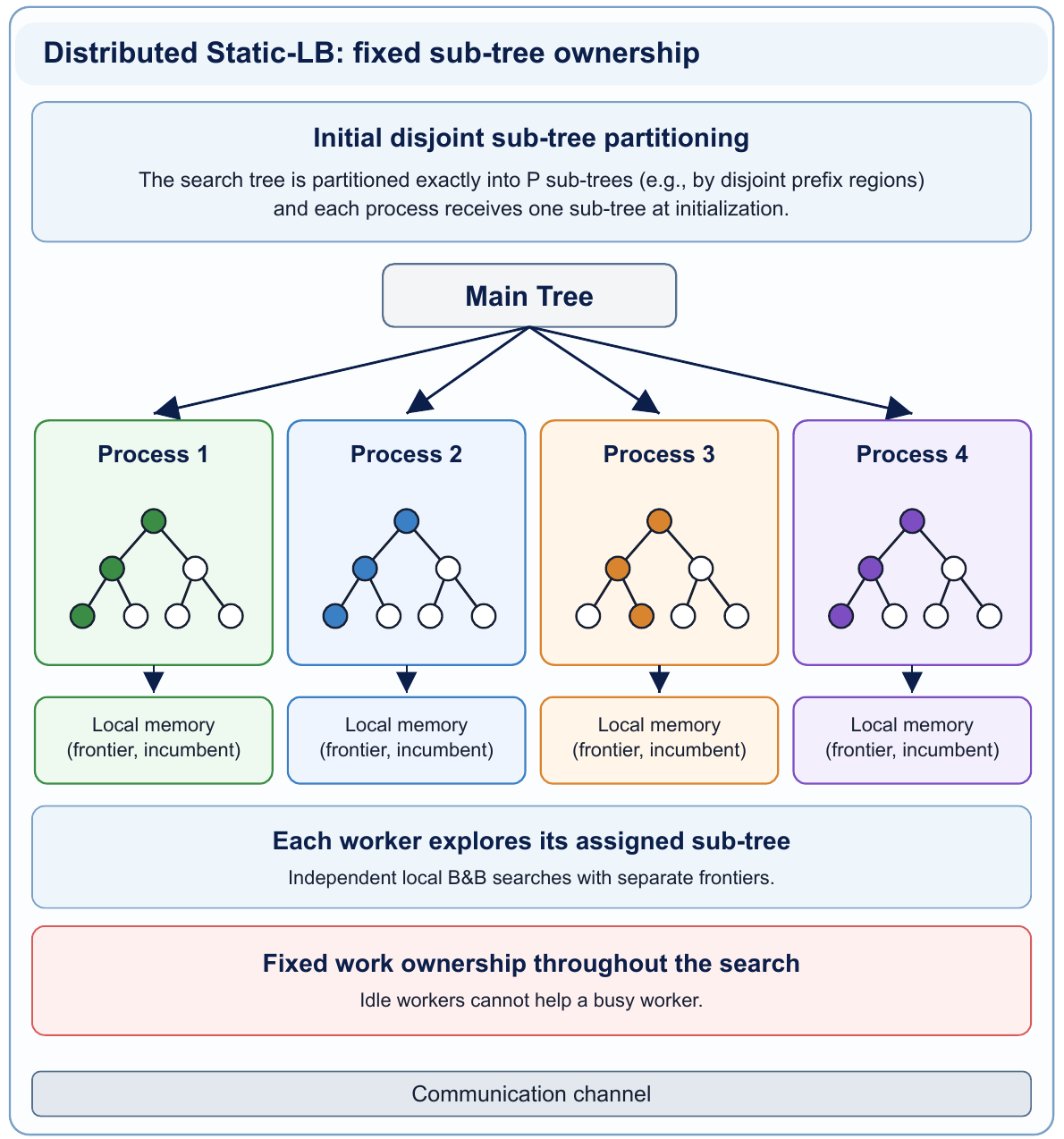}
\caption{Fixed sub-tree ownership in the distributed \StaticLB{} baseline. 
}
\label{fig:static-ownership}
\end{figure}

Figure~\ref{fig:static-ownership} illustrates this limitation with four processes that receive disjoint sub-trees at initialization and maintain independent local frontiers. Consider Process~1 finishing its assigned sub-tree while Process~4 still has substantial unexplored work in its local frontier. Process~1 then becomes idle, but the fixed-ownership rule prevents it from taking any part of Process~4's remaining search. Process~4 must therefore complete that region alone, and the overall execution cannot terminate until its local frontier is exhausted. In this way, the last busy process can determine the completion time even when other processes are already idle, producing the long tail targeted by \RFR{}.

\FloatBarrier

\RFR{} addresses this fixed-ownership limitation by retaining the same structural information for a {coarse initialization} while allowing ownership of live, unexplored frontier work to change at runtime. With a total allocation of $P$ MPI processes, rank 0 is the coordinator and the remaining
\begin{equation}
W=P-1
\end{equation}
processes are compute workers. The prefix generator starts with the empty prefix and repeatedly splits the shallowest existing prefix into its 0- and 1-children until exactly $W$ prefixes exist. At depth $d$, the $d$ highest-ranked binary variables define the prefix decisions. This construction supports non-power-of-two worker counts and creates $W$ disjoint regions whose union is the full binary assignment space.

Each worker receives one initial prefix, creates a persistent incremental B\&B session, and retains its local frontier between communication points. The coordinator performs no LP solving. When a worker becomes idle, live frontier work can be transferred from an active donor through the coordinator, so the imbalance shown in Fig.~\ref{fig:static-ownership} can be addressed after it is actually observed. 

\begin{figure}[!t]
\centering
\includegraphics[width=0.94\columnwidth]{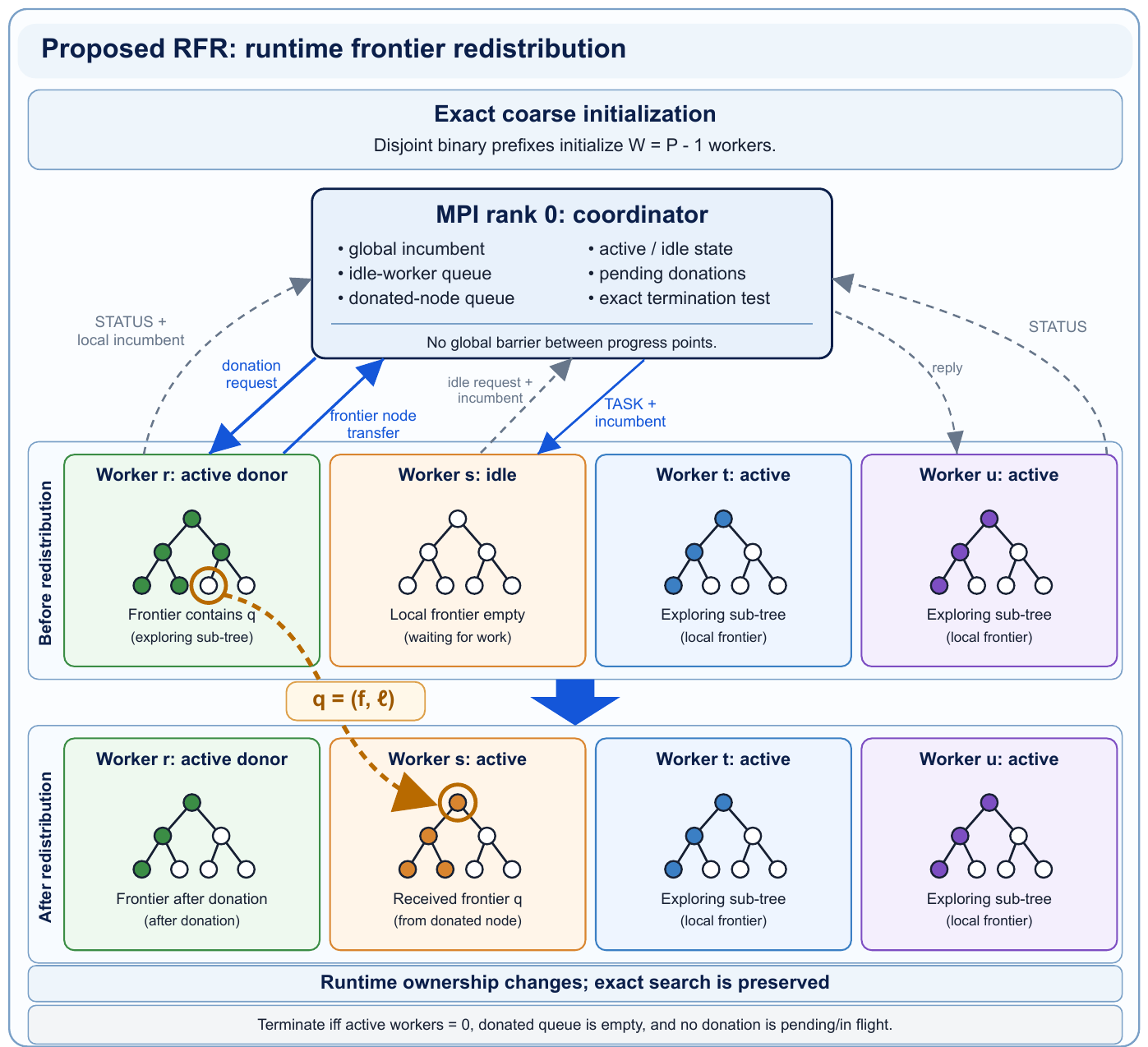}
\caption{Coordinator-mediated Runtime Frontier Redistribution (RFR). 
}
\label{fig:architecture}
\end{figure}

Figure~\ref{fig:architecture} traces one redistribution event in \RFR{}. In the ``Before redistribution'' state, Worker~$s$ has exhausted its local frontier and is idle, while Worker~$r$ remains active with transferable frontier work $q=(\mathbf f,\ell)$. Worker~$s$ reports its idle state to rank~0, and the coordinator uses the next progress report from Worker~$r$ to request a donation. Worker~$r$ transfers $q$ through the coordinator while retaining its own best frontier node. The coordinator then sends the donated item and the current global incumbent to Worker~$s$. In the ``After redistribution'' state, Worker~$s$ has become active again and continues the exact search from $q$, while Worker~$r$ continues exploring its remaining local frontier. Thus, the before-and-after states show a change in runtime ownership without duplicating or altering the represented B\&B subproblem.
\FloatBarrier

\subsection{Incremental progress and work donation}
A worker processes at most $c$ B\&B nodes between progress points; $c=5$ in all reported experiments. If local work remains after the chunk, the worker sends its current incumbent and frontier size to the coordinator. Progress points are asynchronous across workers; there is no global barrier.

A donation is considered when at least one worker is waiting idle and no donation is already pending from the reporting worker. If that worker reports more than one frontier node, the coordinator asks it to donate
\begin{equation}
d_r=\min\{b,F_r-1\}, \label{eq:donation-size}
\end{equation}
where $F_r$ is its reported frontier size and $b$ is the donation batch. The experiments use $b=1$. Importantly, the coordinator does not search globally for the ``heaviest'' worker. Donation is opportunistic: an active worker becomes a donor when it reports progress while idle demand exists and the above conditions hold.

The local donation policy respects the worker's node-selection strategy. Under the reported best-bound policy, the donor temporarily removes its best frontier node, selects the next best-bound candidate(s) for donation, and then restores its own best node. Thus a worker never donates its entire frontier and retains its currently most promising node.

\subsection{Transferred work representation}
A transferable B\&B item is represented as
\begin{equation}
q=(\mathbf f,\ell), \label{eq:workitem}
\end{equation}
where $\mathbf f\in\{-1,0,1\}^{n_b}$ stores the binary decisions along the path ($-1$ means unfixed) and $\ell$ is the inherited LP lower bound. The pair is sufficient to reconstruct the same subproblem on another worker while preserving bound-pruning semantics. A donated item can be in exactly one of three places: a worker frontier, the coordinator's short donated-work queue, or an in-flight message.

When an idle worker receives a donated item, it inserts the item into its local best-bound frontier together with the latest global incumbent and resumes exact search. The coordinator immediately assigns queued donations to waiting workers whenever both are available.

\subsection{Coordinator and worker protocols}
Algorithm~\ref{alg:coord} consolidates the coordinator-side logic described above. The state records whether each worker is active or idle, whether a donation request is pending, and its latest reported frontier size. It also maintains a FIFO queue of idle workers, a short queue of donated nodes, and the best globally reported feasible incumbent.

\begin{algorithm}[!t]
\footnotesize
\caption{RFR coordinator on MPI rank 0}\label{alg:coord}
\begin{algorithmic}[1]
\State Build $W=P-1$ disjoint frequency-ranked prefixes
\State Send one initial work item and current incumbent to each worker
\While{not terminated}
  \State Receive a status, idle request, or donation message
  \If{status from worker $r$}
    \State update global incumbent and latest frontier size $F_r$
    \State $d_r \gets 0$
    \If{idle demand exceeds pending donations}
      \If{$F_r>1$ and no donation from $r$ is pending}
        \State $d_r \gets \min(b,F_r-1)$
        \State mark donation from $r$ pending
      \EndIf
    \EndIf
    \State reply to $r$ with (global incumbent, $d_r$)
  \ElsIf{idle request from worker $r$}
    \State update incumbent; mark $r$ idle and enqueue $r$
  \ElsIf{donation from worker $r$}
    \State enqueue donated items; clear the pending flag for $r$
  \EndIf
  \While{donated work and idle workers are both available}
    \State assign queued task and incumbent to an idle worker
  \EndWhile
  \If{no active worker, queued work, and donation pending}
    \State send STOP to all waiting workers and terminate
  \EndIf
\EndWhile
\end{algorithmic}
\end{algorithm}

Algorithm~\ref{alg:worker} complements this with the persistent worker-side search and donation cycle. A worker that exhausts its local frontier reports its incumbent and blocks waiting for either a new task or a stop message. When it still has work after a chunk, it reports progress, accepts the latest global incumbent, and services a donation request if one is returned.

\begin{algorithm}[!t]
\footnotesize
\caption{RFR worker}\label{alg:worker}
\begin{algorithmic}[1]
\State Receive initial work item and global incumbent
\State Insert the item into a persistent local best-bound frontier
\While{true}
  \If{local frontier is empty}
    \State send IDLE with local incumbent
    \State wait for TASK or STOP
    \If{STOP received} \State \textbf{break} \EndIf
    \State insert received work item; accept global incumbent
  \Else
    \State process at most $c$ B\&B nodes
    \If{frontier remains nonempty}
      \State send STATUS (local incumbent, frontier size)
      \State receive (global incumbent, requested donation count)
      \State accept global incumbent
      \If{donation requested}
        \State  keep best node; remove donation candidates
        \State send donated work item(s) to coordinator
      \EndIf
    \EndIf
  \EndIf
\EndWhile
\end{algorithmic}
\end{algorithm}

\subsection{Exactness and termination}
\textbf{Proposition 1.} \emph{Assuming each LP relaxation is solved correctly, RFR preserves the exactness of the underlying B\&B search.}

\textbf{Proof sketch.} The initial prefixes are disjoint and exhaustive over the binary assignment space. Local B\&B branching partitions each owned region in the standard way. A donation moves an existing unexplored work item: it is removed from the donor before being sent, so ownership is transferred rather than copied. The path-fixing vector in Eq.~\eqref{eq:workitem} preserves the subproblem, and the inherited lower bound remains a valid lower bound for that subproblem. Global incumbent propagation can only introduce valid objective-based pruning because every propagated incumbent is feasible. Finally, the termination test in Algorithm~\ref{alg:coord} declares completion only when there is no active worker, no queued donated node, and no pending donation transfer. At that point, all workers are already blocked in the idle state. Hence no unpruned search region is lost or duplicated and search ends only after the exact B\&B space has been exhausted. $\square$

\subsection{Difference from a pre-generated task pool}
The \Pool{} ablation uses a centralized collection of prefix tasks generated before those tasks are searched. Idle workers can pull unassigned tasks, so assignment is dynamic, but a worker's already active subtree is not generally split again. Once the pool is empty, other workers cannot help a process that happens to be inside a newly revealed heavy subtree. RFR instead creates transferable work from the current live frontier after the search has evolved. This distinction is examined directly in Section~\ref{sec:ablation}.

In summary, RFR extends the fixed-ownership baseline by allowing live frontier ownership to change at runtime while preserving the underlying exact B\&B semantics. The following section evaluates the resulting behavior experimentally.

\section{Experimental methodology}\label{sec:exp}
This section describes the experimental methodology used to evaluate \RFR{} and the comparison baselines. We first present the hardware and software environment, followed by benchmark screening, the final evaluation suite, and the compared methods. We then define the runtime, robustness, imbalance, communication, and search-effort metrics used in the analysis.
\subsection{Hardware and software}


All experiments were conducted on a high-performance computing cluster. The node was equipped with four AMD Opteron 6386 SE processors and approximately 128~GiB of RAM. Each processor contains eight Piledriver compute modules, with two integer cores per module. The system therefore provides 32 compute modules and 64 operating-system-visible CPUs across four NUMA domains.

Distributed execution used MPICH 3.2.1, and LP relaxations were solved using IBM ILOG CPLEX Optimization Studio 12.6.0. Experiments used $P \in \{2,4,8,16,32,64\}$ MPI processes. At $P=64$, the number of processes matched the 64 operating-system-visible CPUs. CPLEX was restricted to one thread per MPI process.

\subsection{Benchmark screening and final suite}

The initial screening covered 27 DFG instances and
$R\in\{1,2,3,4,5,7,10,15\}$, yielding 216 serial candidate
configurations. Each candidate was characterized with the same
custom best-bound B\&B solver using a bounded 20-s or
30,000-node probe; truncated probes were not treated as optimal
solutions. Selected DFGs were then evaluated at additional
resource values, including $R=9$ and $R=13$, with a 600-s limit
to better characterize difficult but solvable cases.

The final suite was selected from these screening results to
cover diverse search difficulty and structure at manageable
experimental cost. Selection used serial search characteristics
rather than the relative performance of the parallel methods,
reducing the risk of favoring RFR. The resulting main suite
contains ten configurations derived from six distinct DFGs
(Table~\ref{tab:benchmarks}). Model size is reported for
transparency, but is not treated as a sufficient indicator of
B\&B difficulty because relaxation quality, branching,
symmetry, incumbent timing, and search-tree structure can
strongly affect runtime.

\begin{table*}
\centering
\caption{Main benchmark configurations, corresponding MILP sizes, and optimal makespans.}
\label{tab:benchmarks}
\begin{tabular}{lrrrrr}
\toprule
ID & $R$ & Binary vars. & Total vars. & Optimal makespan & Evaluation role\\
\midrule
B1  & 2  & 216  & 250  & 91  & Ablation + main\\
B2  & 4  & 442  & 492  & 95  & Ablation + main\\
B3  & 2  & 137  & 163  & 73  & Ablation + main\\
B4  & 1  & 156  & 189  & 115 & Ablation + main\\
B5  & 1  & 166  & 200  & 99  & Main, difficult\\
B6  & 2  & 208  & 241  & 92  & Main\\
B7  & 2  & 216  & 250  & 91  & Main\\
B8  & 3  & 384  & 434  & 95  & Main\\
B9  & 13 & 1313 & 1364 & 105 & Main, large\\
B10 & 9  & 1129 & 1180 & 105 & Main, difficult\\
\bottomrule
\end{tabular}
\end{table*}
\subsection{Compared methods and fixed settings}
The main scalability comparison uses the fixed-ownership MPI \StaticLB{} baseline and RFR, both evaluated using the same custom B\&B codebase and LP backend. The complete ablation on B1--B4 additionally includes:
\begin{itemize}
  \item \None{}: natural-order fixed decomposition with no balancing or incumbent sharing;
  \item \StaticLB{}: an MPI implementation of the frequency-guided rule from \cite{fazlali2025static}, with fixed ownership;
  \item \Sync{}: the same frequency-ranked fixed ownership with blocking all-rank incumbent/activity exchange;
  \item \Async{}: fixed ownership with nonblocking point-to-point all-rank incumbent exchange;
  \item \Pool{}: a centralized pull-based pool of pre-generated prefix tasks; and
  \item \RFR{}: coordinator-mediated redistribution of live unexplored frontier nodes.
\end{itemize}
The ablation therefore separates improved information sharing and dynamic assignment of pre-existing tasks from actual transfer of live frontier ownership. All reported \StaticLB{} measurements come from the MPI baseline evaluated in this campaign, not from the published shared-memory experiments.

All methods use best-bound node selection, Big-M $=1000$, structural pruning disabled, list-derived incumbent seeding disabled, and one CPLEX thread per MPI process. The main campaign uses
\begin{equation}
P\in\{2,4,8,16,32,64\}
\end{equation}
and five repetitions. Every real run has the same external wall-time cap of 7200~s. If the cap expires, optimality is considered uncertified; this does not mean that no feasible solution was found. RFR uses a progress chunk of $c=5$ processed B\&B nodes and a donation batch of $b=1$ frontier node. The ablation baselines use fixed communication intervals: synchronous exchange every 100 processed nodes, asynchronous progress every 10 nodes, and a pool-size factor of four for the pre-generated task pool.

Comparisons use the same total MPI-process allocation $P$. RFR reserves rank 0 for coordination and therefore has $P-1$ LP-solving workers, whereas the fixed methods use all $P$ ranks for search. The results are consequently same-allocation comparisons, not equal-compute-worker comparisons; the coordinator is part of the cost of the proposed architecture.

\subsection{Metrics and statistical treatment}
For each solved configuration and process count, the primary runtime statistic is the median across valid repetitions and the interquartile range (IQR) summarizes run-to-run variability. For common solved configurations we define the exact runtime ratio
\begin{equation}
R_T=\frac{T_{\mathrm{Static}}}{T_{\mathrm{RFR}}}, \label{eq:runtime-ratio}
\end{equation}
so $R_T>1$ favors RFR. Multiplicative ratios are summarized with the geometric mean. If \StaticLB{} times out while RFR solves in $T_{\mathrm{RFR}}$, then
\begin{equation}
\frac{7200}{T_{\mathrm{RFR}}}
\end{equation}
is reported only as a lower bound, not an exact speedup.

Mechanistic metrics include processed-node ratio, cumulative LP-time ratio, worker idle fraction, communication fraction, and the static tail ratio
\begin{equation}
R_{\mathrm{tail}}=\frac{T_{\max\,\mathrm{rank}}}{T_{\mathrm{mean\,rank}}}. \label{eq:tail-ratio}
\end{equation}
The idle and communication fractions for RFR are normalized by aggregate worker capacity $(P-1)T_{\mathrm{search}}$. Associations are summarized using Spearman rank correlation. For the geometric-mean runtime ratio, we additionally use a benchmark-cluster bootstrap. Benchmark configurations are resampled as clusters, so process-count observations from the same benchmark are not treated as independent. Nonparametric ablation tests are used only as supporting evidence because process-count blocks derived from the same DFG are not fully independent.

\section{Results}\label{sec:results}
This section evaluates \RFR{} against \StaticLB{} from both performance and search-behavior perspectives. We first examine time-to-optimality and robustness, then analyze long-tail imbalance, search effort, communication overhead, and scale-up behavior. These results are used to identify not only whether \RFR{} is faster, but also why its behavior differs from fixed ownership.
\subsection{Main time-to-optimality and robustness}
Across 60 benchmark/process-count configurations, RFR certifies optimality in 59/60 (98.3\%), while \StaticLB{} solves 48/60 (80.0\%). There are 48 common solved configurations; RFR is faster in 45 and \StaticLB{} in three. Eleven additional configurations are solved only by RFR, while B10/$P=4$ times out for both methods. No configuration is solved only by \StaticLB{}.

The geometric-mean exact runtime ratio over the 48 common solved configurations is 8.08$\times$ in favor of RFR. The median ratio is 9.33$\times$, with an IQR of approximately 1.73$\times$--28.69$\times$. A benchmark-cluster bootstrap gives a 95\% confidence interval of approximately [4.43, 14.11] for the geometric mean. The effect strengthens at higher process counts. For $P\ge8$, RFR solves all 40 configurations, \StaticLB{} solves 31, and all 31 common solved cases favor RFR. The common-case geometric-mean ratio in this subset is 19.42$\times$, with a benchmark-cluster bootstrap 95\% interval of [9.68, 37.92].

\begin{table}
\centering
\caption{Main comparison by total MPI process count. Ratios are computed only on configurations solved by both methods.}
\label{tab:perp}
\setlength{\tabcolsep}{3pt}
\begin{tabular}{rrrrrr}
\toprule
$P$ & RFR solved & Static solved & Common & RFR wins & GM ratio\\
\midrule
2  & 10/10 & 8/10 & 8 & 6 & 1.84\\
4  & 9/10  & 9/10 & 9 & 8 & 1.47\\
8  & 10/10 & 8/10 & 8 & 8 & 9.32\\
16 & 10/10 & 8/10 & 8 & 8 & 13.09\\
32 & 10/10 & 8/10 & 8 & 8 & 21.30\\
64 & 10/10 & 7/10 & 7 & 7 & 63.39\\
\bottomrule
\end{tabular}
\end{table}

\begin{figure*}
\centering
\includegraphics[width=0.95\textwidth]{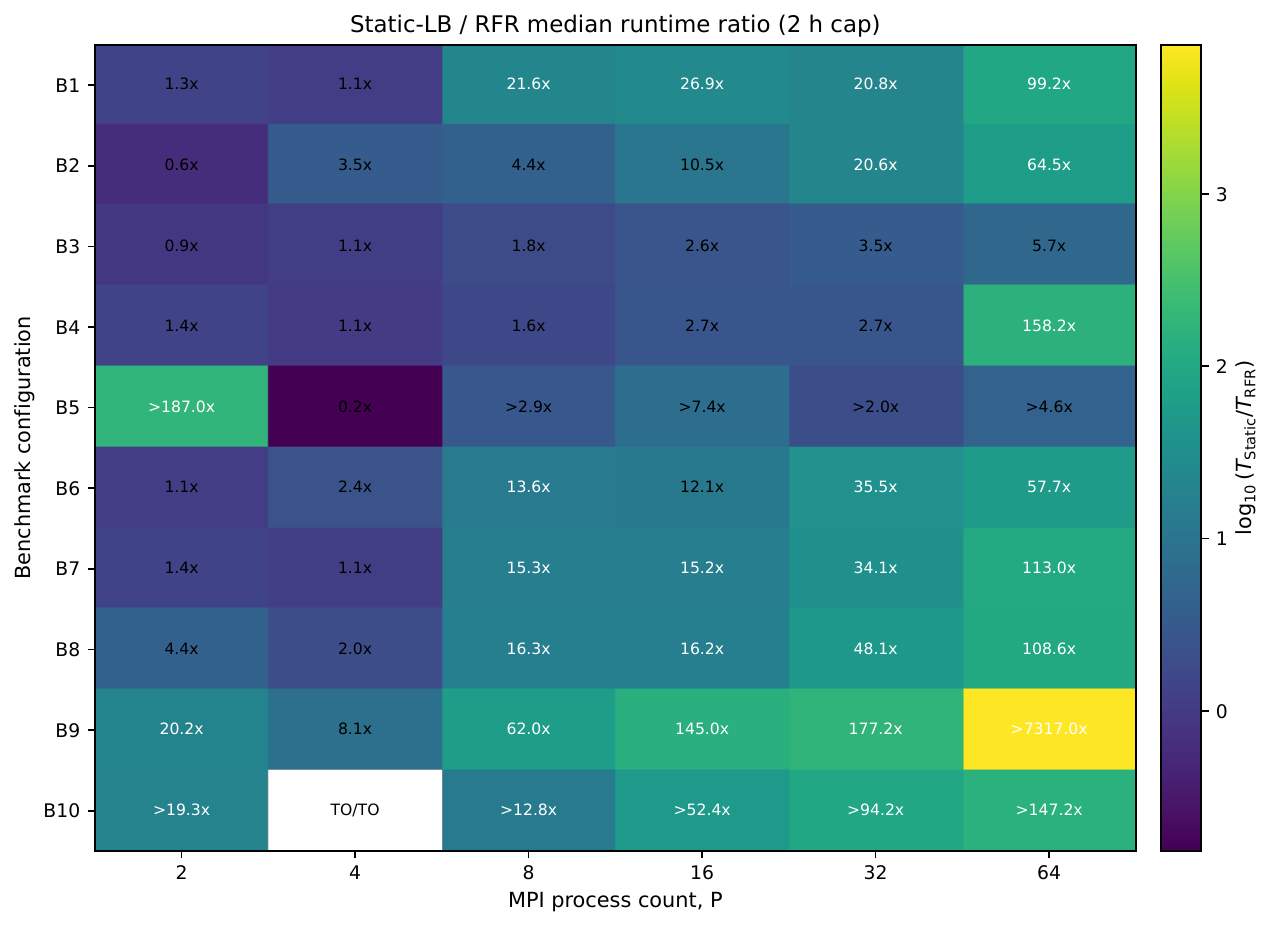}
\caption{Median runtime ratio $T_{\mathrm{Static}}/T_{\mathrm{RFR}}$ under the 2-hour cap. Entries marked with ``$>$'' are lower bounds because \StaticLB{} timed out.}
\label{fig:heatmap}
\end{figure*}

Figure~\ref{fig:heatmap} gives the configuration-level ratios. Exact ratios below one at B2/$P=2$, B3/$P=2$, and B5/$P=4$ are important counterexamples: runtime redistribution is not universally faster. Above $P=8$, however, every common solved case favors RFR. Cells marked with a greater-than sign are timeout-derived lower bounds rather than exact ratios.

\begin{figure}
\centering
\includegraphics[width=\columnwidth]{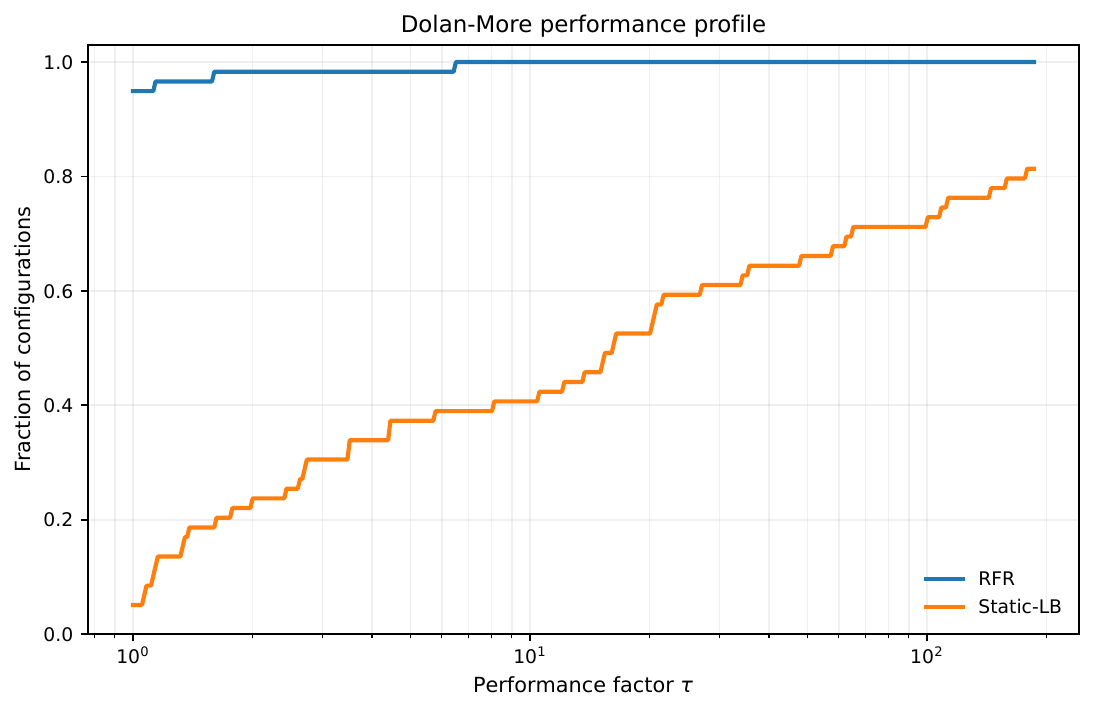}
\caption{Dolan--Mor\'e performance profile for the 59 configurations solved by at least one main method. A timeout for one method is treated as an infinite performance ratio.}
\label{fig:profile}
\end{figure}

The Dolan--Mor\'e performance profile in Fig.~\ref{fig:profile} summarizes how consistently each method remains within a factor $\tau$ of the best solved time on each eligible configuration. At $\tau=1$, RFR is the best-performing method on 56 of the 59 eligible configurations, compared with three for Static-LB. It shows that the result is not driven only by a few extreme ratios. A complementary cactus plot reporting absolute median runtime and solved count is provided in Appendix~\ref{app:cactus} and confirms that RFR reaches a larger solved set at substantially lower runtime budgets.

\subsection{Static long-tail imbalance}
\begin{figure}
\centering
\includegraphics[width=\columnwidth]{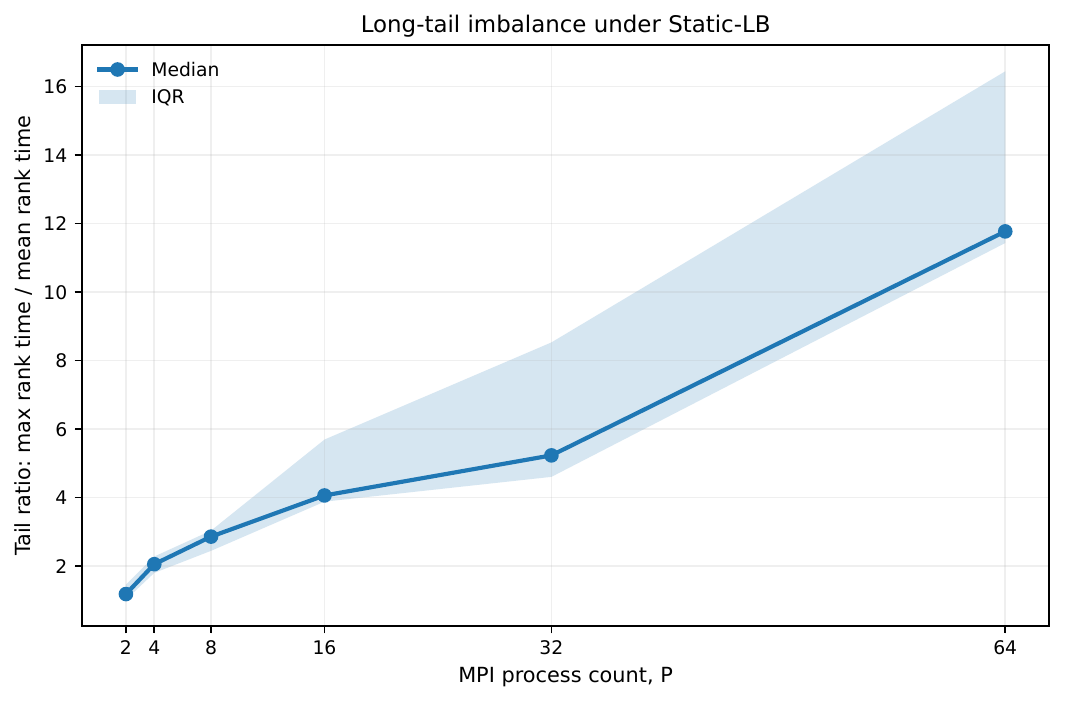}
\caption{Growth of long-tail imbalance under \StaticLB{}. The line is the median across usable benchmark configurations and the band is the IQR.}
\label{fig:tail}
\end{figure}

The clearest systems-level signal is the growth of the static completion tail. The median $T_{\max\,\mathrm{rank}}/T_{\mathrm{mean\,rank}}$ for \StaticLB{} rises from 1.18 at $P=2$ to 11.77 at $P=64$ (Fig.~\ref{fig:tail}). The Spearman correlation between exact runtime ratio and static tail ratio is approximately $\rho=0.790$. This association does not prove causality, but it is directly aligned with the fixed-ownership failure mode that RFR is designed to address.

B4/$P=64$ is a particularly clear example. \StaticLB{} requires about 5738~s, whereas RFR requires 36.28~s, an exact same-process-count ratio of about 158.2$\times$. At the same point, the static tail ratio is 54.06. The static search also processes about 4.70$\times$ as many nodes and accumulates about 4.69$\times$ as much LP time. Thus, the late completion is accompanied by a different search trajectory rather than being a communication artifact.

\subsection{Search-work effects}
Load balance alone does not explain the results. On the 48 common solved configurations, the geometric-mean processed-node ratio \StaticLB{}/RFR is approximately 3.05$\times$ and the median ratio is 3.13$\times$; RFR processes fewer nodes in 41/48 cases. The geometric-mean cumulative LP-time ratio is approximately 2.92$\times$. The runtime ratio has strong positive Spearman associations with processed-node ratio ($\rho\approx0.846$) and LP-time ratio ($\rho\approx0.829$).

\begin{figure}
\centering
\includegraphics[width=\columnwidth]{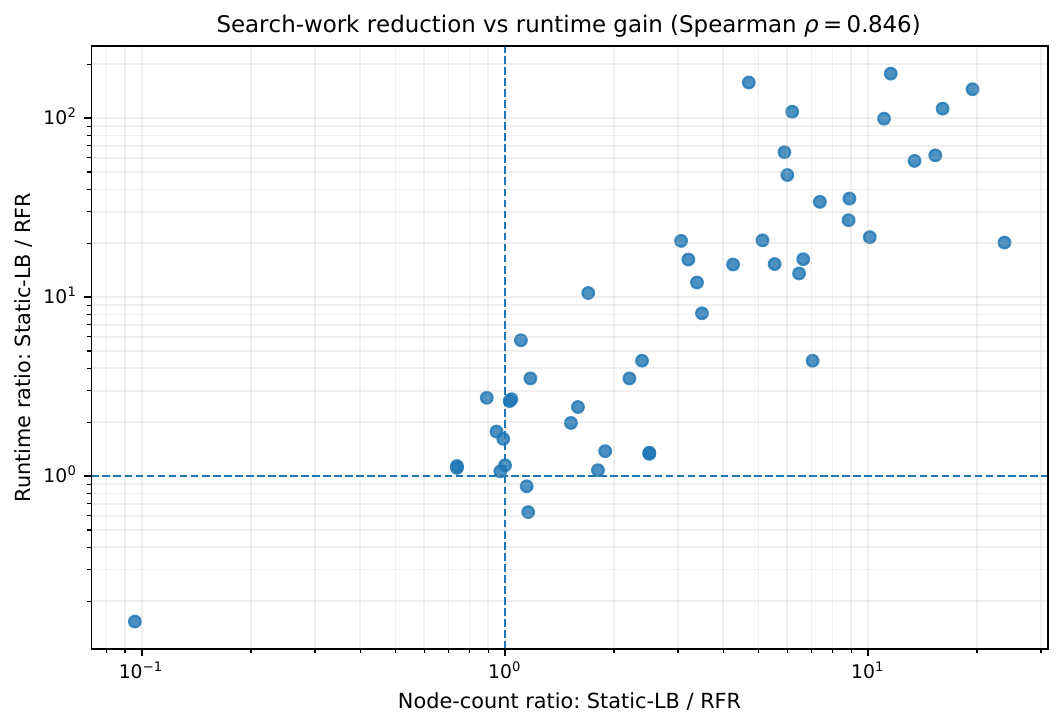}
\caption{Processed-node ratio versus runtime ratio on common solved configurations. Both axes are logarithmic; values above one favor RFR.}
\label{fig:work}
\end{figure}

Figure~\ref{fig:work} shows the node-work relationship. Runtime redistribution changes the relative timing of regions explored by different workers, which can cause a useful incumbent to appear earlier and prune more of the remaining tree. The effect is configuration dependent, and the main reversal at B5/$P=4$ is informative: RFR requires about 5261~s versus 810~s for \StaticLB{}. The RFR trajectory processes about 5.26 million nodes versus about 0.50 million for \StaticLB{} and accumulates more than 11,400~s of LP work. Its communication fraction is only about 0.03\%, so this loss is not explained by messaging overhead; it is an unfavorable search-order outcome. Retaining this counterexample bounds the claim and shows why B\&B runtime cannot be interpreted as fixed work divided by $P$.

\subsection{Communication, idleness, and variability}
The dynamic protocol adds status/reply messages, idle requests, incumbent propagation, and work donations. Table~\ref{tab:overhead} reports medians across RFR benchmark configurations. Median communication fraction remains around 0.04--0.05\% through $P=32$ and rises to 0.458\% at $P=64$. Communication is therefore not the dominant component of median runtime in this campaign, although individual $P=64$ cases can have larger communication fractions. Idle fraction grows with concurrency, reaching a median of about 5.91\% at $P=64$, as more workers compete for a finite and evolving frontier.

\begin{table}
\centering
\caption{Median RFR worker-capacity fractions across benchmark configurations.}
\label{tab:overhead}
\begin{tabular}{rcc}
\toprule
$P$ & Idle fraction (\%) & Communication fraction (\%)\\
\midrule
2  & 0.0000 & 0.0538\\
4  & 0.0191 & 0.0511\\
8  & 0.2800 & 0.0432\\
16 & 0.7048 & 0.0434\\
32 & 2.0212 & 0.0423\\
64 & 5.9121 & 0.4580\\
\bottomrule
\end{tabular}
\end{table}

RFR is also more variable across repetitions than the fixed baseline. The median IQR/median ratio over analyzed cells is approximately 9.7\% for RFR and 1.5\% for \StaticLB{}. This is expected for an asynchronous search whose donation timing can perturb exploration order. Medians and IQRs are therefore more appropriate summaries than a single run or an arithmetic mean.

Large idle fractions in some individual configurations do not necessarily imply a failed donation mechanism. They can indicate limited simultaneously useful frontier width or long periods in which the current search state offers little exportable work. In particular, RFR cannot manufacture useful parallelism when the exact frontier temporarily contains only one promising owned node per active worker.

\subsection{Non-monotonic scale-up and representative hard cases}
\begin{figure}
\centering
\includegraphics[width=\columnwidth]{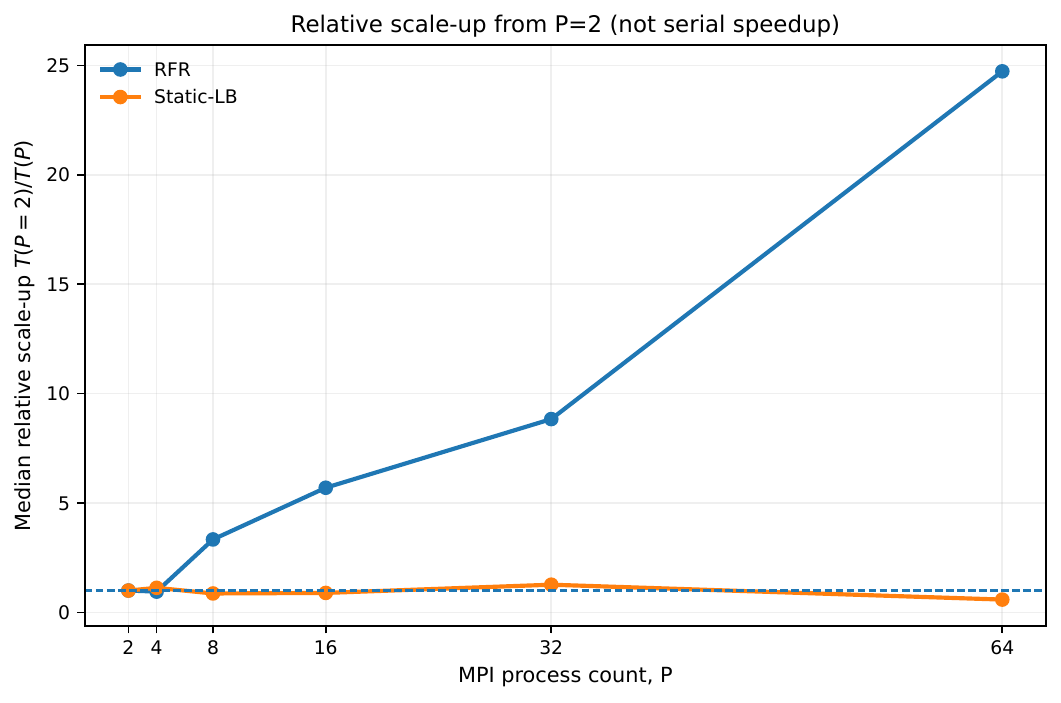}
\caption{Median relative scale-up from $P=2$. This quantity is not serial speedup.}
\label{fig:scaleup}
\end{figure}

Figure~\ref{fig:scaleup} reports relative scale-up $T(P=2)/T(P)$, not serial speedup. The median RFR scale-up reaches approximately 24.73$\times$ at $P=64$, while the median \StaticLB{} value among completed configurations is about 0.59. Several individual RFR curves are nevertheless non-monotonic. B8 is slower at $P=4$ than $P=2$ and slightly slower at $P=16$ than $P=8$. B10 times out at $P=4$ while solving at $P=2$ and $P\ge8$. These behaviors are consistent with parallel search-order effects rather than a fixed-work strong-scaling model.

Table~\ref{tab:cases} collects representative cases that illustrate different mechanisms. B9/$P=64$ is especially important: \StaticLB{} does not certify optimality within two hours, while RFR has a median runtime of 0.984~s and processes roughly 2123 nodes. The corresponding $>7317\times$ value is only a lower bound, not an exact speedup. B10 shows a robustness difference: \StaticLB{} times out at every tested $P$, while RFR solves five of six process counts; the one common failure is $P=4$.

\begin{table*}
\centering
\caption{Representative configurations illustrating long-tail, search-order, and timeout behavior. ``$>$'' denotes a lower bound from the 7200-s cap.}
\label{tab:cases}
\begin{tabular}{llrrrl}
\toprule
Case & $P$ & Static median (s) & RFR median (s) & Static/RFR & Main observation\\
\midrule
B4  & 64 & 5738.04 & 36.282 & 158.2 & Static tail ratio 54.06\\
B5  & 4  & 809.71  & 5260.80 & 0.154 & Unfavorable RFR search trajectory\\
B9  & 64 & timeout & 0.984 & $>7317$ & RFR node count collapses to about 2123\\
B10 & 4  & timeout & timeout & -- & Both fail within the two-hour cap\\
B10 & 64 & timeout & 48.898 & $>147.2$ & RFR certifies optimality; Static-LB does not\\
\bottomrule
\end{tabular}
\end{table*}

\section{Ablation study}\label{sec:ablation}
The complete six-method ablation contains 24 benchmark/process-count blocks: B1--B4, six process counts, and five repetitions per method. RFR is the fastest method in 21/24 blocks. The three exceptions are B1/$P=4$ (\Async{}), B2/$P=2$ (\Pool{}), and B3/$P=2$ (\StaticLB{}). All occur at low process counts, where donation opportunities are limited and overhead or a favorable fixed search trajectory can dominate.

\begin{table*}
\centering
\caption{Pairwise ablation summary against RFR over the 24 complete B1--B4 blocks. A comparator/RFR ratio above one favors RFR. Holm-adjusted $p$ values are from one-sided paired Wilcoxon signed-rank tests with the alternative that the comparator is slower than RFR.}
\label{tab:ablation}
\begin{tabular}{lrrrrr}
\toprule
Comparator & RFR wins & Losses & Geometric-mean ratio & Median ratio & Holm-adjusted $p$\\
\midrule
\None{}     & 22 & 2 & 5.019 & 3.083 & $2.62\times10^{-5}$\\
\StaticLB{} & 22 & 2 & 5.011 & 3.126 & $2.62\times10^{-5}$\\
\Sync{}     & 21 & 3 & 2.325 & 2.531 & $8.46\times10^{-4}$\\
\Async{}    & 21 & 3 & 1.935 & 2.175 & $8.46\times10^{-4}$\\
\Pool{}     & 23 & 1 & 5.551 & 4.164 & $2.62\times10^{-5}$\\
\bottomrule
\end{tabular}
\end{table*}

The comparison with \Sync{} and \Async{} shows that incumbent sharing alone does not reproduce the full benefit of changing work ownership. The contrast with \Pool{} isolates a different issue: dynamic assignment of pre-existing tasks is not equivalent to splitting a worker's live frontier. The strongest example is B4/$P=16$, where \Pool{} has a median runtime of about 4346~s and RFR about 51.9~s. This timing difference is consistent with the pool's inability to split a heavy task after assignment, although the timing alone is not direct proof of the internal causal path for that run.

A Friedman test over the six methods gives $\chi^2\approx47.190$ with $p\approx5.20\times10^{-9}$. The one-sided paired Wilcoxon tests in Table~\ref{tab:ablation}, corrected by Holm's procedure, also support the pairwise advantage of RFR. We treat these $p$ values as supporting evidence rather than the primary claim because process-count observations derived from the same DFG are not fully independent. The effect sizes, per-benchmark behavior, and mechanistic measurements are more informative for this study.

\section{Discussion}\label{sec:discussion}
\subsection{Mechanism and interpretation}

\StaticLB{} develops increasingly long completion tails as the MPI process count grows, despite its frequency-guided initial partitioning. \RFR{} reduces the impact of this imbalance on the tested HLS MILP configurations, particularly for $P\geq 8$. However, the runtime differences cannot be attributed solely to improved worker utilization. Redistributing frontier nodes changes the order in which search regions are explored, potentially affecting incumbent discovery, pruning decisions, and the amount of LP work performed. We therefore interpret the runtime results alongside per-rank imbalance, processed-node counts, and cumulative LP time.

This distinction is important for both unusually large improvements and regressions. At B9/$P=64$, \StaticLB{} reaches the 7200-s time limit, so the reported runtime ratio is a lower bound rather than an exact speedup. Conversely, B5/$P=4$ demonstrates that redistribution can produce a less favorable search trajectory, making \RFR{} slower than \StaticLB{}. These cases show why wall-clock comparisons alone are insufficient to characterize the behavior of parallel exact search.

\subsection{Threats to validity}
\textbf{Internal validity.} All methods use the same generated MILP, custom B\&B codebase, CPLEX LP backend, node-selection strategy, Big-M value, and single-thread LP setting. Five repetitions and robust summaries reduce sensitivity to run-to-run noise. Nevertheless, asynchronous donation timing can alter search order, so exact replay of a dynamic run is not guaranteed; this variability is itself reported.

\textbf{Construct validity.} Same-$P$ comparisons use the same total MPI-process allocation, but RFR dedicates one process to coordination and therefore has one fewer LP-solving worker. The reported ratios are consequently not equal-worker speedups. The relative scale-up in Fig.~\ref{fig:scaleup} uses $P=2$ as its reference and is explicitly not serial speedup. Timeout-derived ratios are reported only as lower bounds.

\textbf{External validity.} The experiments use an older AMD Opteron platform and CPLEX 12.6.0 and cover ten configurations derived from six unique DFGs in one HLS application family. Evaluation on multi-node systems and more recent hardware remains outside the scope of the present study.

\textbf{Statistical validity.} Process-count points from the same DFG are related rather than independent experimental units. For this reason, benchmark-cluster bootstrapping is used for the main multiplicative effect, and inferential tests in the ablation are treated as secondary to effect sizes and benchmark-wise analysis.

\subsection{Implications for systems architecture and design automation}
For HLS and related design-automation workloads, exact compile-time optimization is itself an irregular systems workload. A structure-aware static partition remains useful for initial distribution, but runtime observability becomes important when the true cost of search regions cannot be known a priori. RFR is intentionally a simple centralized architecture suitable for the scale tested here: rank 0 manages ownership and termination while workers remain independent between progress points. At larger multi-node scales, the single coordinator may become a limitation and hierarchical or decentralized redistribution would be a natural extension, as suggested by larger generic B\&B systems \cite{eckstein2015pebbl,shinano2016parascip,helbecque2025pgas}.

These results highlight the difference between initial search-space partitioning and runtime work ownership. Frequency-guided decomposition provides disjoint starting regions, but fixed ownership cannot respond when one of those regions develops a substantially heavier search frontier. \RFR{} uses worker progress reports and idle requests to transfer unexplored frontier nodes between workers while preserving their branching decisions and inherited lower bounds. The HLS solver can therefore respond to observed workload imbalance without modifying the MILP formulation or replacing its underlying B\&B engine.

\section{Conclusion}\label{sec:conclusion}
This paper replaces fixed subtree ownership with coordinator-mediated redistribution of live unexplored B\&B frontier nodes for MILP-based behavioral synthesis. The proposed RFR protocol preserves exact search while allowing idle workers to resume work created inside active subtrees. Across 60 main benchmark/process-count configurations, RFR solves 59 versus 48 for the frequency-based static baseline. It is faster in 45 of 48 common solved configurations and obtains an 8.08$\times$ geometric-mean same-process-count runtime ratio. For $P\ge8$, every common solved comparison favors RFR. Mechanistic analysis links the improvement both to growth of long-tail imbalance under fixed ownership and to reductions in processed nodes and cumulative LP work caused by changed search trajectories. The six-method ablation further shows that incumbent sharing and pre-generated task pooling do not reproduce the full benefit of transferring live frontier ownership. Future work should evaluate hierarchical or decentralized coordination on multi-node systems, broader MILP families, and modern solver/platform combinations.

\section*{Funding}
This research did not receive any specific grant from funding agencies in the public, commercial, or not-for-profit sectors.

\section*{Declaration of competing interest}
The authors declare that they have no known competing financial interests or personal relationships that could have appeared to influence the work reported in this paper.

\section*{Data and Code Availability}
The data and code supporting the findings of this study are available from the corresponding author upon reasonable request.

\appendices
\section{Resource-Constrained Behavioral-Synthesis MILP}
\label{app:milp}

\begin{figure*}[!t]
    \centering
    \includegraphics[width=0.85\textwidth]{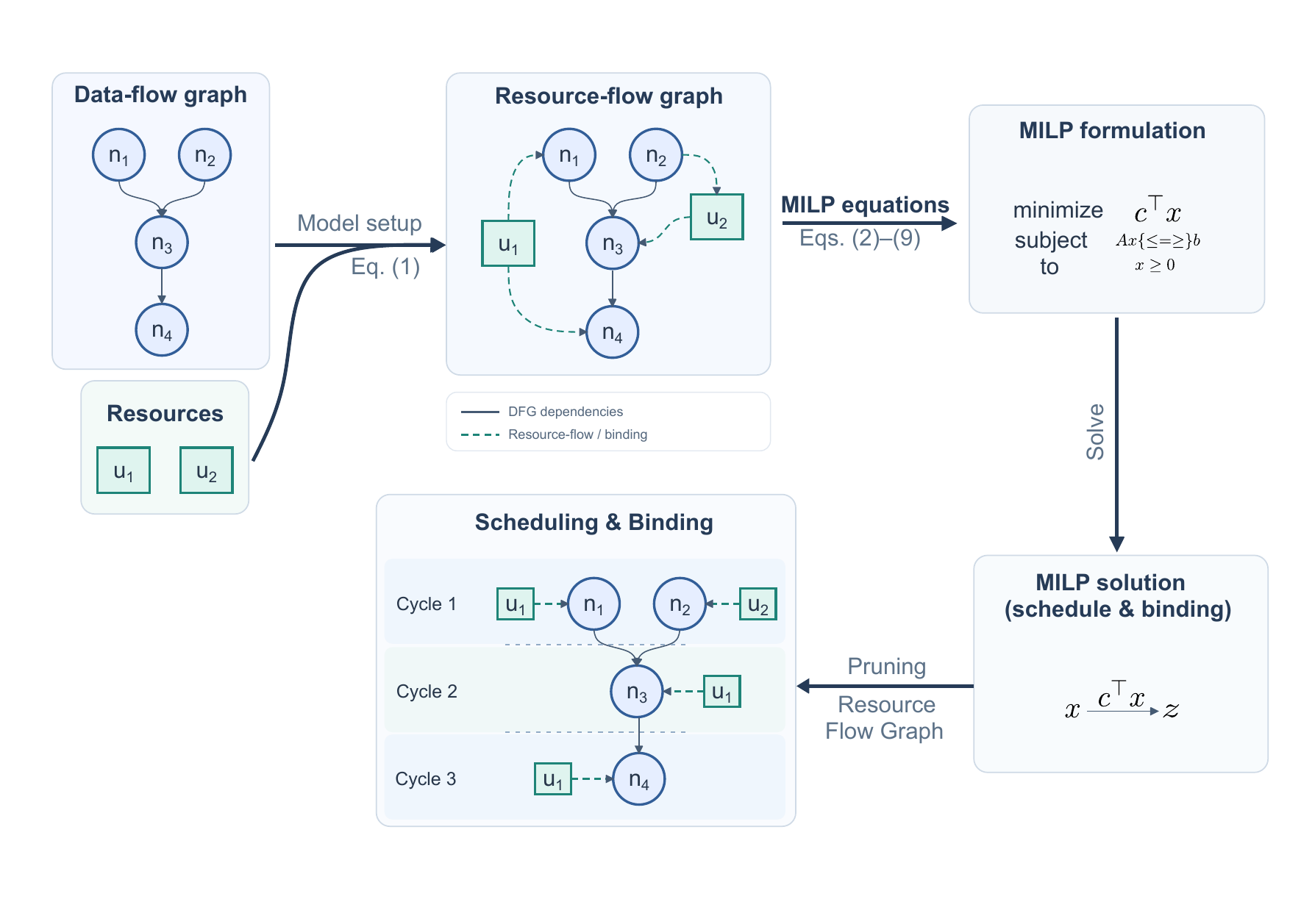}
    \caption{Illustrative MILP-based HLS scheduling and binding example with four unit-duration operations and two available resource instances. The workflow shows the input DFG and resources, the corresponding resource-flow representation, the MILP formulation and solution, and the resulting schedule and binding.}
    \label{fig:app_hls_milp}
\end{figure*}

This appendix records the resource-constrained behavioral-synthesis MILP used by all methods in the main text. The formulation is included for completeness and to make the experimental optimization model explicit; it is not a contribution of the present work. The same formulation and its broader resource-flow construction are described in the earlier shared-memory subtree-decomposition study \cite{fazlali2025static}. The contribution of the main text concerns the distributed branch-and-bound execution and runtime frontier redistribution built on top of this unchanged optimization model.

\subsection{Formulation}
Let the DFG be $G=(V,E)$, where operation $i\in V$ has duration $d_i$ and resource type $r(i)$. For each resource type $r$, let $V_r\subseteq V$ be the operations using that type. The parameter $R$ denotes the maximum number of available instances per used resource type. We define
\begin{equation}
K_r=\min\{R,|V_r|\}, \qquad \mathcal K_r=\{1,\ldots,K_r\}.
\end{equation}
Let $\mathcal A_r$ denote the admissible directed immediate-order arcs between operations in $V_r$ after DFG reachability has removed contradictory directions. For $(i,j)\in\mathcal A_r$, binary $y_{ij}^{r}$ indicates that $j$ is the immediate resource-flow successor of $i$. To describe the two endpoint selector families by their role in the generated constraints, let $a_{ik}^{r}$ indicate that operation $i$ is selected as a chain start on instance $k$, and $b_{ik}^{r}$ indicate that $i$ is selected as a chain end. Start times are $s_i\ge0$ and the makespan is $C_{\max}\ge0$.

The objective is
\begin{equation}
\min C_{\max}. \label{eq:app_obj}
\end{equation}
For every operation, exactly one resource-flow successor or chain end and exactly one predecessor or chain start are selected:
\begin{align}
\sum_{j:(i,j)\in\mathcal A_r} y_{ij}^{r}+\sum_{k\in\mathcal K_r}b_{ik}^{r} &= 1, \label{eq:app_flowout}\\
\sum_{j:(j,i)\in\mathcal A_r} y_{ji}^{r}+\sum_{k\in\mathcal K_r}a_{ik}^{r} &= 1. \label{eq:app_flowin}
\end{align}
For each physical resource instance,
\begin{align}
\sum_{i\in V_r}a_{ik}^{r} &\le 1, \qquad k\in\mathcal K_r, \label{eq:app_startone}\\
\sum_{i\in V_r}a_{ik}^{r}-\sum_{i\in V_r}b_{ik}^{r} &=0, \qquad k\in\mathcal K_r. \label{eq:app_endbalance}
\end{align}
DFG precedence is enforced by
\begin{equation}
s_i+d_i\le s_j, \qquad (i,j)\in E. \label{eq:app_precedence}
\end{equation}
For a selectable resource order $i\rightarrow j$, the generated Big-M row is
\begin{equation}
s_i-s_j+M y_{ij}^{r}\le M-d_i. \label{eq:app_bigm}
\end{equation}
Thus $y_{ij}^{r}=1$ implies $s_i+d_i\le s_j$. The formulation includes the paired disjunctive rows only when both resource-order directions remain admissible; pairs already ordered by DFG reachability are governed by Eq.~\eqref{eq:app_precedence}. For each terminal operation $i$,
\begin{equation}
C_{\max}\ge s_i+d_i. \label{eq:app_makespan}
\end{equation}
All $y_{ij}^{r}$, $a_{ik}^{r}$, and $b_{ik}^{r}$ are binary. The experiments use $M=1000$.

\subsection{Illustrative four-operation example}
Figure~\ref{fig:app_hls_milp} connects the input DFG and available resources to the resource-flow representation, MILP formulation, and resulting schedule and binding. The example contains four unit-duration operations, $n_1$--$n_4$, and two available resource instances, $u_1$ and $u_2$.

The data-flow graph on the left contains two initially independent operations, $n_1$ and $n_2$, both of which must complete before $n_3$ can execute; $n_3$ in turn precedes $n_4$. The available resources are represented by $u_1$ and $u_2$. These model inputs determine the feasible scheduling and binding choices represented by the MILP.

The resource-flow view preserves the original DFG dependencies with solid edges and adds the selected resource-flow and binding relations with dashed edges. These additional relations encode which physical resource executes each operation and serialize operations that share the same resource. They complement, rather than replace, the precedence constraints of Eq.~\eqref{eq:app_precedence}.

The MILP block summarizes how these elements enter the optimization model. Equation~\eqref{eq:app_obj} minimizes the makespan. Equations~\eqref{eq:app_flowout}--\eqref{eq:app_endbalance} construct valid resource-flow chains and associate their endpoints with physical instances. Equation~\eqref{eq:app_precedence} preserves the DFG dependencies, Eq.~\eqref{eq:app_bigm} activates selected resource-order relations, and Eq.~\eqref{eq:app_makespan} links terminal-operation completion to the makespan. In the experiments, this MILP is not handed to CPLEX as a complete MIP search: the custom B\&B engine owns branching and frontier management, while CPLEX is used for LP relaxations, as described in the main text.

The scheduling-and-binding view at the bottom shows the resulting three-cycle schedule. In cycle~1, $n_1$ executes on $u_1$ while $n_2$ executes concurrently on $u_2$. Operation $n_3$ then executes on $u_1$ in cycle~2, followed by $n_4$ on $u_1$ in cycle~3. The resulting makespan is therefore $C_{\max}=3$ cycles. The schedule respects the DFG dependencies while preventing overlap among operations assigned to the same physical resource. This small example is intended only to make the unchanged optimization model concrete; the runtime frontier-redistribution mechanism studied in the main text operates above this model at the B\&B search layer.

\section{Complementary Cactus Plot}
\label{app:cactus}
\begin{figure}[!t]
    \centering
    \includegraphics[width=0.95\columnwidth]{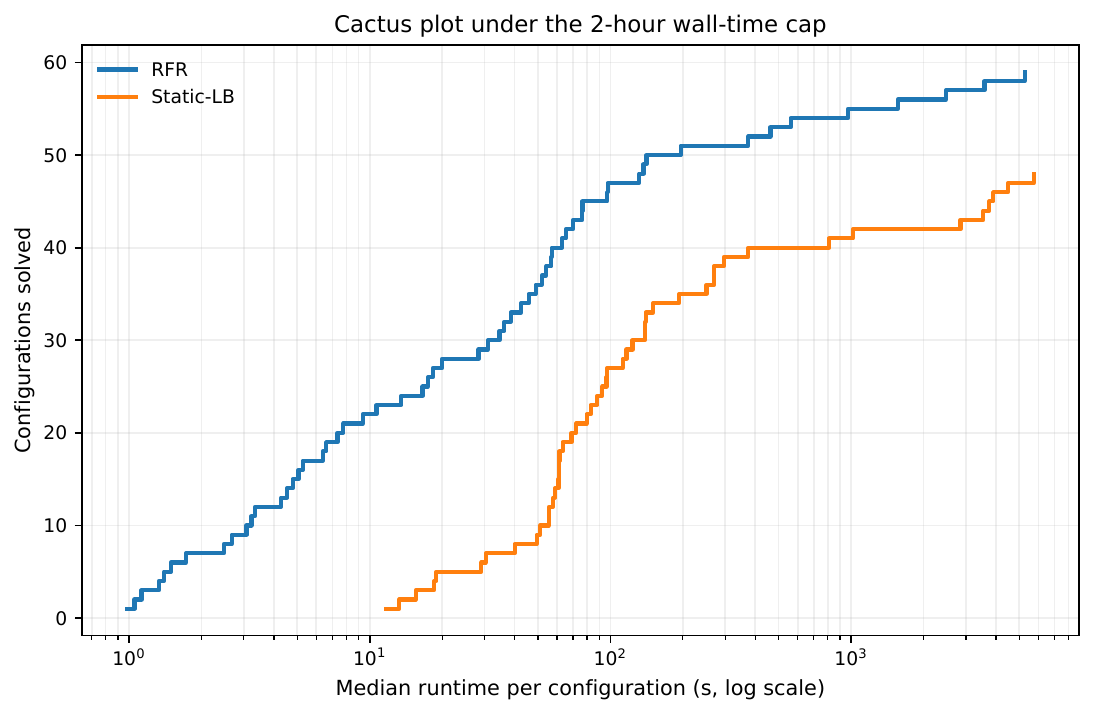}
    \caption{Cactus plot under the 7200-s wall-time cap.}
    \label{fig:app_cactus}
\end{figure}
Figure~\ref{fig:app_cactus} complements the Dolan--Mor\'e performance profile in the main text by retaining absolute median runtime and solved count under the common 7200-s wall-time cap. The RFR curve rises earlier and reaches a larger solved set, indicating that more configurations are certified within smaller runtime budgets. The separation between the two curves is especially pronounced at moderate and large budgets, while the final plateau reflects the higher overall solve count achieved by RFR.

\FloatBarrier
\bibliographystyle{IEEEtran}
\bibliography{references}
\end{document}